\pdfoutput=1
\documentclass[10pt,a4paper]{article}
\usepackage[margin=2.55cm]{geometry}
\usepackage[T1]{fontenc}
\usepackage[utf8]{inputenc}
\usepackage{amsmath,amssymb,amsthm}
\IfFileExists{newtxtext.sty}{\usepackage{newtxtext,newtxmath}}{\usepackage{txfonts}}
\usepackage[scaled=.95]{helvet}
\usepackage{mathpartir,microtype,booktabs,tabularx,listings,xcolor,titlesec,enumitem,needspace,placeins}
\usepackage{tikz}
\usetikzlibrary{arrows.meta,positioning,fit,backgrounds,shapes.multipart}
\usepackage[most]{tcolorbox}

\definecolor{accent}{HTML}{1F5F8B}
\definecolor{chgc}{HTML}{0B7A68}
\definecolor{regc}{HTML}{B45309}
\definecolor{asrc}{HTML}{6D3FC4}
\definecolor{rulec}{HTML}{8A1C4A}
\definecolor{codec}{HTML}{24292F}
\definecolor{ckc}{HTML}{0550AE}
\definecolor{csc}{HTML}{116329}
\definecolor{cnc}{HTML}{953800}
\definecolor{ccmc}{HTML}{6E7781}
\definecolor{leanc}{HTML}{2F6F5E}
\definecolor{conjc}{HTML}{9A6700}
\definecolor{defbg}{HTML}{EEF6F1}
\definecolor{exbg}{HTML}{F6F4EE}
\definecolor{warnbg}{HTML}{FDF6EC}

\usepackage[colorlinks,linkcolor=accent,citecolor=accent,urlcolor=accent]{hyperref}

\titleformat*{\section}{\Large\bfseries\sffamily\color{accent}}
\titleformat*{\subsection}{\large\bfseries\sffamily\color{accent}}
\titleformat*{\paragraph}{\bfseries\sffamily\color{accent}}
\setlist[description]{font=\normalfont\sffamily\bfseries\color{accent}}

\lstdefinelanguage{TypeScript}{
  morekeywords={type,interface,export,import,from,function,const,let,for,while,if,else,
    throw,try,catch,finally,new,return,readonly,number,string,void,boolean,unknown,any,
    extends,true,false,null,undefined,async,await,class,private,static,
    Effects,AtMost,Join,SafeInt,Dense,Fresh,Footprint,
    Int32Array,Uint16Array,Uint8Array,Map,WeakMap,Set,Promise,Error,RangeError},
  sensitive=true,
  morecomment=[l]{//},
  morecomment=[s]{/*}{*/},
  morestring=[b]",
  morestring=[b]'
}

\theoremstyle{definition}
\newtheorem{definition}{Definition}
\newtheorem{example}[definition]{Example}
\newtheorem{theorem}{Theorem}

\theoremstyle{remark}

\newcommand{\paperbox}[3]{%
  \tcolorboxenvironment{#1}{
    enhanced,breakable,
    colback=#2,colframe=#2,boxrule=0pt,frame hidden,sharp corners,
    borderline west={2.5pt}{0pt}{#3},
    left=9pt,right=7pt,top=5pt,bottom=5pt,
    before skip=9pt,after skip=9pt
  }%
}
\paperbox{definition}{defbg}{accent}
\paperbox{theorem}{defbg}{leanc}
\paperbox{proposition}{defbg}{accent}
\paperbox{example}{exbg}{accent}
\paperbox{remark}{warnbg}{conjc}

\newtcolorbox{epistemicbox}{
  enhanced,breakable,
  colback=defbg,colframe=defbg,boxrule=0pt,frame hidden,sharp corners,
  borderline west={2.5pt}{0pt}{leanc},
  left=9pt,right=7pt,top=6pt,bottom=6pt,
  before skip=8pt,after skip=10pt
}

\newcommand{\ruleName}[1]{\textcolor{rulec}{\textsc{#1}}}
\newcommand{\chg}[1]{\textcolor{chgc}{\mathsf{#1}}}
\newcommand{\reg}[1]{\textcolor{regc}{\mathsf{#1}}}

\newcommand{\status}[1]{\textcolor{leanc}{\textsf{\small[#1]}}}
\newcommand{\statuso}[1]{\textcolor{accent}{\textsf{\small[#1]}}}
\newcommand{\statusc}[1]{\textcolor{conjc}{\textsf{\small[#1]}}}
\newcommand{\keep}{\chg{keep}}
\newcommand{\init}{\chg{init}}
\newcommand{\scalar}{\chg{scalar}}
\newcommand{\extend}{\chg{extend}}
\newcommand{\grow}{\chg{grow}}
\newcommand{\any}{\chg{any}}
\newcommand{\val}{\reg{values}}
\newcommand{\st}{\reg{spines}}
\newcommand{\vw}{\reg{views}}
\newcommand{\fld}{\reg{fields}}

\newcommand{\len}[1]{|#1|}
\newcommand{\sem}[1]{\llbracket#1\rrbracket}
\newcommand{\kF}{\mathsf{field}}
\newcommand{\kC}{\mathsf{cell}}
\newcommand{\kE}{\mathsf{elem}}
\newcommand{\kS}{\mathsf{spine}}
\newcommand{\kI}{\mathsf{id}}

\ExplSyntaxOn
\NewDocumentCommand{\code}{m}{%
  \textcolor{codec}{\texttt{%
    \tl_set:Nn \l_tmpa_tl { #1 }
    \tl_replace_all:Nnn \l_tmpa_tl { -- } { -{-} }
    \tl_replace_all:Nnn \l_tmpa_tl { << } { <{}< }
    \tl_replace_all:Nnn \l_tmpa_tl { >> } { >{}> }
    \tl_replace_all:Nnn \l_tmpa_tl { / } { /\allowbreak }
    \tl_use:N \l_tmpa_tl
  }}%
}
\NewDocumentCommand{\lean}{m}{%
  \textcolor{leanc}{\texttt{\small
    \tl_set:Nn \l_tmpa_tl { #1 }
    \tl_replace_all:Nnn \l_tmpa_tl { . } { .\allowbreak }
    \tl_replace_all:Nnn \l_tmpa_tl { \_ } { \_\allowbreak }
    \tl_use:N \l_tmpa_tl
  }}%
}
\ExplSyntaxOff

\title{\sffamily\bfseries\color{accent}TScert: Foundational Type-Safety Verification\\for Strict TypeScript\\[4pt]
  \large\normalfont\color{black}Architecture, Mechanized Soundness in Lean~4, Trust Boundaries,\\and Experience on 58\,kLOC of TypeScript}
\author{Cristiano Calcagno\\[2pt]
  \small\texttt{https://github.com/cristianoc/TScert}}
\date{December 2026}

\begin{document}
\maketitle

\begin{abstract}\noindent
TypeScript brings static typing to JavaScript at scale, yet remains
unsound even with \code{--strict} and every other strictness flag
enabled: \code{any}, type assertions, covariant mutable arrays, and
bivariant methods (plus unchecked indexed reads under \code{--strict})
can yield \code{undefined} at a \code{string} type or throw
\code{TypeError} at runtime. We present \textbf{TScert}, a foundational
verifier for strict TypeScript backed by a mechanized operational
calculus and soundness proof in Lean~4.

TScert decouples untrusted synthesis from proved checking: a
compiler-API front end parses strict TypeScript into a core AST and
declaration graph; the verifier synthesizes types, footprints, effects,
instantiations, and loop invariants; and a single forward pass
(\lean{SinglePass}) validates every node and edge against proved rules
for bounded effect polymorphism, declared reachability, per-module
confined state, and scoped callbacks. The headline theorem,
\lean{unitAccepted\_sound}, proves with zero \code{sorry} and zero
project axioms (315\,kLOC of Lean~4) that every accepted unit never
gets stuck and satisfies its return, effect, and postcondition
contracts under conforming inputs. Remaining assumptions---parsing,
lowering, ECMA-262 agreement, declarative library contracts, and cache
replay---form an explicit, adversarially tested trust surface.

At \code{v2.1.0}, we evaluate TScert on over 58\,kLOC of TypeScript.
First, TScert modularly verifies 100\% of the verifiable code in its
own front end (\code{tools/} corpus: 48,094~LOC, 57~modules,
1,178~functions, 26,583~statements), confining unmodeled host hooks to
four audited wrappers (504~LOC, 19~functions). Second, under the same
theorem and zero extra axioms, TScert verifies all 12 modules of the
Pretext text-layout library~\cite{pretext} (410~units, 9,804~LOC) with
every array read proved in bounds statically, zero escape hatches,
48 audited guards, and two upstream out-of-bounds bugs reproduced under
Node.
\end{abstract}

\section{Introduction}\label{sec:intro}

TypeScript has become the default statically typed language for web and
server-side JavaScript engineering. Its rapid adoption rests in part on
deliberate compromises in soundness~\cite{bierman2014understanding}:
TypeScript remains unsound even with \code{--strict} and every other
strictness compiler option enabled (including
\code{noUncheckedIndexedAccess}, \code{exactOptionalPropertyTypes}, and
\code{noPropertyAccessFromIndexSignature}). Mutable arrays are covariant,
method parameters are bivariant, type assertions (\code{e as T},
\code{e!}) bypass static checks, and \code{any} propagates silently
through declarations regardless of compiler flags. Under \code{--strict}
alone, indexed array reads also omit bounds checks; enabling
\code{noUncheckedIndexedAccess} widens every indexed read to include
\code{undefined}, rejecting safe indexed loops unless programmers insert
unchecked assertions or redundant runtime fallbacks.

\needspace{24\baselineskip}
\begin{example}[Three programs separating \code{tsc} from TScert]\label{ex:three}
Consider three short strict TypeScript functions:
\begin{lstlisting}[language=TypeScript]
// (a) Stale length after mutation: tsc --strict accepts; Node returns undefined.
export function stale(xs: string[]): string {
  const n = xs.length;
  xs.pop();
  return xs[n - 1];
}

// (b) Safe indexed loop: noUncheckedIndexedAccess rejects; TScert verifies.
export function total(xs: string[]): number {
  let n = 0;
  for (let i = 0; i < xs.length; i++) n += xs[i].length;
  return n;
}

// (c) Covariant mutable array: tsc accepts under every flag; Node throws TypeError.
export function shout(xs: string[]): string[] {
  const ys: (string | number)[] = xs;
  ys.push(1);
  return xs.map((x) => x.toUpperCase());
}
\end{lstlisting}
TypeScript's \code{--strict} mode accepts \code{stale}, even though
\code{xs.pop()} invalidates the cached length \code{n} and \code{xs[n - 1]}
evaluates to \code{undefined} at return type \code{string}; TScert
rejects \code{stale} because the return obligation has inferred type
\code{string | undefined}. Conversely, \code{noUncheckedIndexedAccess}
rejects \code{total} at \code{xs[i].length}, whereas TScert proves
$0 \le i < \len{\mathit{xs}}$ and element presence on every iteration.
Finally, TypeScript accepts \code{shout} under every compiler flag,
allowing \code{ys.push(1)} to corrupt \code{xs} and crash
\code{x.toUpperCase()} under Node; TScert rejects the aliasing
assignment because writable arrays have invariant element types.
\end{example}

This paper introduces \textbf{TScert}, an independent foundational
verifier for strict TypeScript. Rather than adding runtime wrappers to
enforce gradual soundness~\cite{rastogi2015safe,richards2015concrete} or
redesigning TypeScript into a restricted compiled
dialect~\cite{ball2019static}, TScert verifies existing, idiomatic
strict TypeScript programs directly against a mechanized operational
model in Lean~4~\cite{moura2021lean4}, erasing all specifications with
zero verifier-inserted runtime overhead and requiring no ownership type
system.

\paragraph{Design principles.}
Four architectural choices govern TScert:
\begin{enumerate}[leftmargin=1.5em,itemsep=2pt]
\item \textbf{Soundness as absence of stuck states and wrong values.}
  Every accepted unit satisfies a step-indexed safety property in the
  Wright--Felleisen shape~\cite{wright1994syntactic}: from any
  conforming input environment and kinded heap, its lowered calculus
  program never gets stuck and any normal return inhabits its declared
  return type. Exceptions in the exception family and divergence are
  permitted outcomes.
\item \textbf{Untrusted proposals, proved single-pass checking.}
  Inspired by foundational proof-carrying code~\cite{necula1997proof,appel2001indexed},
  TScert decouples heuristic inference from soundness. Expression types,
  generic instantiations, function footprints, and loop-head invariants
  are synthesized as untrusted proposals and validated by one proved
  forward pass (\lean{SinglePass}). Acceptance depends solely on the
  checked pass; rejection means \emph{unverified}.
\item \textbf{Types state sound runtime invariants; framing is tolerant.}
  Mutable arrays, records, dictionaries, \code{Set}, and \code{Map} are
  invariant; methods are read-only and receiver-relative~\cite{abadi1996theory};
  assertions \code{e as T} and \code{e!} generate checked proof
  obligations; \code{any} is rejected. To preserve heap facts across
  writes and calls without ownership types, TScert uses \emph{tolerant
  frames}: relational change bounds over kinded heap regions.
\item \textbf{Minimal, explicit trust.}
  Unmodeled JavaScript corner cases are rejected at an enforced language
  boundary rather than approximated silently. Every assumption outside
  the Lean proof---parser correspondence, AST lowering, ECMA-262
  agreement, audited standard-library specifications, external API models,
  and cache replay---is documented in an explicit trust surface
  and tested independently by adversarial tests and Node executions.
\end{enumerate}

\begin{epistemicbox}
\noindent\textbf{\sffamily\color{leanc}Epistemic status and scope.}
Every claim in this paper carries one of three epistemic statuses:
\begin{itemize}[leftmargin=1.4em,itemsep=1pt,topsep=3pt]
\item \status{Proved in Lean} --- mechanized in \lean{Verification}
  with zero \code{sorry} and checked by \lean{Verification.Tests.AxiomCheck}
  and \lean{Verification.FramingLogic.TolerantFrames.Tests.AxiomCheck} to depend
  exclusively on Lean~4's three standard axioms
  (\lean{propext}, \lean{Classical.choice}, \lean{Quot.sound}).
\item \statusc{Audited / TCB} --- part of the explicit trust surface
  outside the Lean proof (Section~\ref{sec:trust}), guarded by automated
  adversarial tests and Node differential tests.
\item \statuso{Measured} --- empirically recorded at release
  \code{v2.1.0} (commit \code{f4223912a}, December 2026) with exact
  denominators and scopes.
\end{itemize}
\end{epistemicbox}

\paragraph{Contributions.}
This paper introduces the TScert project and makes four contributions:
\begin{enumerate}[leftmargin=1.5em,itemsep=2pt]
\item \textbf{End-to-end foundational verifier architecture}
  (Section~\ref{sec:arch}): a six-stage verification pipeline
  combining untrusted proposal synthesis, proved single-pass checking
  per strongly connected component (SCC), and a content-addressed
  verification cache with proved replay soundness
  (\lean{replayedUnit\_sound}).
\item \textbf{Mechanized semantic and type-theoretic foundations}
  (Sections~\ref{sec:semantics}--\ref{sec:pass}): an untyped JavaScript
  core calculus with stratified kinded worlds, positive recursive types
  and parameterized recursive equations, tolerant-frame effects with
  bounded effect polymorphism, declared reachability, and per-module
  confined state, safe-integer linear arithmetic, and the headline CLI
  soundness theorem \lean{unitAccepted\_sound}, enforced exhaustively by
  Lean's type checker over every verification unit form.
\item \textbf{Explicit trust accounting and host-boundary engineering}
  (Section~\ref{sec:trust}): a six-layer trust surface, audited
  standard-library specifications, tagged external API models (instantiated
  for TypeScript~7's compiler API), and a structured triage policy for
  resolving verifier rejections on real codebases without weakening
  soundness.
\item \textbf{Empirical evaluation on over 58\,kLOC of real TypeScript}
  (Section~\ref{sec:eval}): 100\% proved-mode modular verification of
  TScert's own verifiable front end (pinned \code{tools/} corpus:
  48,094~LOC, 57~modules, 1,178~functions, 26,583~statements) beside
  four audited host-boundary wrappers (504~LOC); end-to-end static
  bounds verification of all 12~modules (410~units, 9,804~LOC) of
  Pretext~\cite{pretext} under the exact same proved verifier and
  \lean{unitAccepted\_sound} (zero extra axioms, zero escape hatches,
  cold under the default 60\,s timeout) with two genuine upstream bounds
  bugs reproduced under Node; and a 3,876-case regression suite.
\end{enumerate}

\section{Architecture and Verification Pipeline}\label{sec:arch}

TScert ships as a standalone CLI (\code{@cristianoc/tscert}) comprising
a Node.js front end (strict TypeScript ES-module \code{.mts} files)
and a native verifier binary (\code{verifier}, compiled from Lean~4). A file is
admitted only when claimed by a \code{tsconfig.json} with
\code{"strict": true}.

\begin{figure}[t]
\centering
\begin{tikzpicture}[
  node distance=9mm and 10.5mm,
  font=\footnotesize\sffamily,
  stage/.style={
    draw=accent, rounded corners=2pt, thick,
    minimum width=3.35cm, minimum height=1.08cm,
    align=center, fill=exbg, inner sep=4pt
  },
  proved/.style={
    draw=leanc, rounded corners=2pt, very thick,
    minimum width=3.65cm, minimum height=1.08cm,
    align=center, fill=defbg, inner sep=4pt
  },
  store/.style={
    draw=regc, dashed, rounded corners=2pt, thick,
    minimum width=12.6cm, minimum height=0.78cm,
    align=center, fill=warnbg, inner sep=4pt
  },
  arr/.style={-{Stealth[length=2.2mm]}, thick, color=accent!85!black},
  parr/.style={-{Stealth[length=2.2mm]}, thick, color=leanc}
]
  \node[stage] (s1) {\textbf{1. Parse \& Decl. Graph}\\{\scriptsize TS Compiler API (\code{tools/})}};
  \node[stage, right=of s1] (s2) {\textbf{2. Control-Flow Graph}\\{\scriptsize CFG \& Eval. Order (\code{FlowJson})}};
  \node[stage, right=of s2] (s3) {\textbf{3. Proposal Synthesis}\\{\scriptsize Types, Effects, Insts (\code{Synthesis})}};

  \node[stage, below=10mm of s1] (s4) {\textbf{4. Calculus Lowering}\\{\scriptsize Calculus CFG \code{Request} (\code{Lowering})}};
  \node[stage, right=of s4] (s5) {\textbf{5. Loop-Head Proposals}\\{\scriptsize Linear Candidates (\code{HeadInference})}};
  \node[proved, right=of s5] (s6) {\textbf{\color{leanc}6. Proved Single Pass}\\{\scriptsize \lean{SinglePass} + \lean{unitAccepted\_sound}}};

  \node[store, below=8mm of s5] (cache) {\textbf{\color{regc}Content-Addressed Verification Cache} --- SHA-256 over binary, libs, \code{.mts}, runtime \& inputs (\lean{replayedUnit\_sound})};

  \draw[arr] (s1) -- node[above=2pt,font=\scriptsize\ttfamily]{Fragment} (s2);
  \draw[arr] (s2) -- node[above=2pt,font=\scriptsize\ttfamily]{FlowGraph} (s3);
  \draw[arr] (s3.south) -- ++(0,-4.5mm) -| (s4.north);
  \draw[arr] (s4) -- node[above=2pt,font=\scriptsize\ttfamily]{Request} (s5);
  \draw[parr] (s5) -- node[above=2pt,font=\scriptsize\ttfamily]{Unit} (s6);

  \draw[arr, dashed, color=regc] (s4.south) -- (s4.south |- cache.north);
  \draw[arr, dashed, color=regc] (s5.south) -- (cache.north);
  \draw[parr, dashed, color=regc] (s6.south) -- (s6.south |- cache.north);

  \node[below=2.5mm of cache, font=\scriptsize\sffamily] (out)
    {\textbf{Verdict per SCC unit:} \textcolor{leanc}{\texttt{verified}} \textbar{} \textcolor{conjc}{\texttt{unsupported}} \textbar{} \textcolor{rulec}{\texttt{unverified}} \textbar{} \textcolor{ccmc}{\texttt{exhausted}} \textbar{} \textcolor{cnc}{\texttt{error}}};
\end{tikzpicture}
\caption{TScert's six-stage verification pipeline. Stages~1--5 (warm
cream) are untrusted elaboration and proposal synthesis; Stage~6 (pale
mint) is the proved single forward pass whose acceptance implies
unit safety (\lean{PassUnitSafe}) via \lean{unitAccepted\_sound}
(Theorem~\ref{thm:headline}). Every stage and replay passes through the
content-addressed verification cache.}\label{fig:pipeline}
\end{figure}
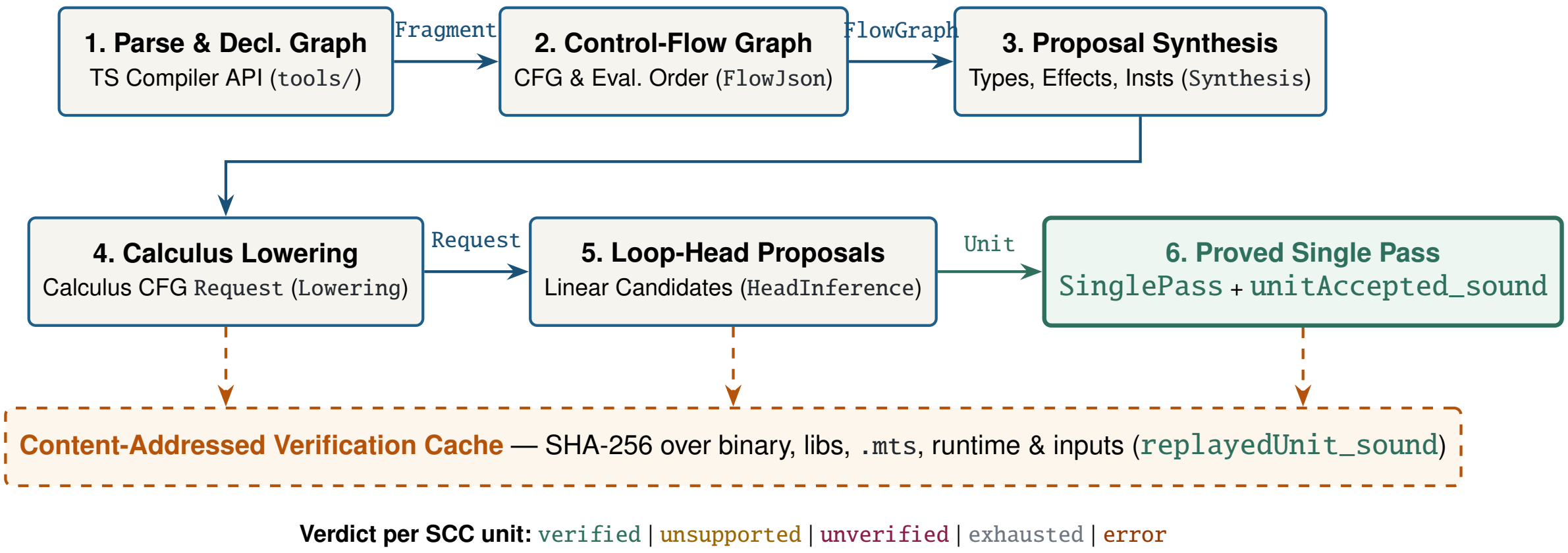

\subsection{Six-Stage Pipeline}

Figure~\ref{fig:pipeline} depicts the end-to-end flow:
\begin{enumerate}[leftmargin=1.5em,itemsep=2pt]
\item \textbf{Parse source and collect declarations} (\code{tools/}).
  The front end invokes TypeScript's compiler API under the project's
  strict \code{tsconfig.json}, verifies that TypeScript read identical
  source bytes, desugars selected constructs (such as \code{switch} to
  labeled blocks), rejects excluded syntax at the parser boundary,
  parses JSDoc specification annotations (\code{@requires},
  \code{@ensures}, \code{@invariant}, \code{@stable},
  \code{@callbackRequires}) and \code{Effects} specifications, and emits
  a JSON core AST (called a \emph{Fragment}) alongside a declaration
  graph of referenced types, library specifications, and imports.
\item \textbf{Construct the control-flow graph} (\lean{FlowJson}).
  The verifier decodes the Fragment with strict field-name validation (checked
  against TypeScript by automated schema tests) and builds a
  type-independent statement control-flow graph recording operand
  evaluation order, parameter defaults, destructuring schedules,
  \code{finally} duplication, and exception edges.
\item \textbf{Synthesize untrusted proposals} (\lean{Synthesis}).
  A forward walk over the control-flow graph proposes expression types,
  binding storage contracts, generic call instantiations, and callee
  effect specifications. Because every proposal is checked later by the
  proved pass, bugs in synthesis can cause rejection but never unsound
  acceptance.
\item \textbf{Lower to the calculus graph} (\lean{Lowering}).
  Source expressions, statements, closures, and annotations lower into
  a calculus control-flow graph (\lean{Request}) over a shared table of
  recursive type equations, plus a diagnostic source map that plays no
  role in acceptance.
\item \textbf{Propose loop-head invariants} (\lean{HeadInference}).
  Loop heads receive candidate linear and separation invariants. Any
  candidate that fails incoming-edge checking is dropped and the unit
  re-runs, settling on the largest inductive subset of candidates
  without altering the soundness argument.
\item \textbf{Check in one proved forward pass} (\lean{SinglePass}).
  Each module partitions into \emph{code units}: its module
  initialization body and the strongly connected components (SCCs) of
  its top-level functions (grouping mutually recursive functions). A
  bounded persistent pool of verifier worker processes validates every node
  and edge of each SCC in topological order (modulo back-edges to loop
  heads).
\end{enumerate}

A file's outcome is the first non-accepted unit verdict among five
distinct statuses: \code{verified} (every unit accepted by the proved
pass), \code{unsupported} (front-end validation or lowering rejected a
construct), \code{unverified} (the pass rejected a typing or state
obligation), \code{exhausted} (a per-unit solver or loop-inference
budget elapsed), or \code{error} (a tool failure, never cached).

\subsection{Content-Addressed Caching and Replay Soundness}

Verifying large TypeScript projects requires incremental caching without
weakening soundness. Every pipeline stage executes through a
content-addressed verification cache (\code{pipeline/stages.mts}) whose
SHA-256 key binds both the stage's inputs and the exact digest of the
verifier binary, its linked libraries, the Node runtime, and the
front-end modules. Editing any input file, imported declaration, or
component of the verifier produces a new key and invalidates stale
results automatically.

Two mechanisms keep cached results faithful to fresh execution. First,
front-end parsing records every file read during compilation inside an
isolated compiler process, ensuring that changes to transitive
dependencies always trigger re-parsing. Second, replaying a cached
unit verdict carries the same formal guarantee as re-running the
checker: Lean proves (\lean{replayedUnit\_sound},
Section~\ref{sec:theorem}) that, under SHA-256 collision resistance on
canonical unit inputs, any cached acceptance entry establishes
\lean{UnitAccepted} and \lean{PassUnitSafe} for the exact requesting
unit.

\subsection{Implementation Scale}

Table~\ref{tab:codebase} summarizes the size of TScert's codebase at
release \code{v2.1.0} (commit \code{f4223912a}). The Lean~4 verification
library and executables total 315,322 lines across 447 files, verified
with \code{warningAsError}, zero \code{sorry}, and zero project axioms;
the strict TypeScript front end (\code{tools/*.mts}) comprises
48,318 lines across 61 modules (zero \code{any}, every
\code{as}/\code{!} audited by \code{tools/unchecked.mts}), alongside
declarative foreign-contract overlays in \code{tools/contracts/}.

\begin{table}[t]
\centering\small
\begin{tabularx}{\textwidth}{@{}lrr>{\raggedright\arraybackslash}X@{}}
\toprule
Subsystem & Files & LOC & Role in TScert\\
\midrule
\lean{Verification/Semantics/} & 90 & 65,830 & Operational calculus, kinded worlds, per-module ownership, heaps, safety, effects, normal/exceptional exits, framing\\
\lean{Verification/Types/} & 35 & 23,934 & Positive recursive types, clause meets, recursive equations, subtyping certificates, type-graph maps\\
\lean{Verification/Programs/} & 189 & 151,430 & Control-flow graph machine, expression rules, effect-polymorphic \lean{SinglePass} checker and soundness proofs\\
\lean{Verification/Source/} & 98 & 61,473 & Fragment AST, CFG construction, synthesis, lowering, head inference, \lean{unitAccepted\_sound}\\
\lean{Verification/FramingLogic/} & 22 & 10,048 & Standalone paper formalizations for Tolerant Frames and the Effect Language\\
\lean{Verification/Tests/} & 11 & 2,009 & Axiom checks (\lean{AxiomCheck}) and operational execution-model tests\\
Lean CLI entry points & 2 & 598 & \code{Main.lean} (\code{verifier}) and \code{ProposalsExperiment.lean}\\
\midrule
\textbf{Lean~4 total} & \textbf{447} & \textbf{315,322} & \textbf{Zero \code{sorry}; zero project axioms}\\
\midrule
Front end (\code{tools/*.mts}) & 61 & 48,318 & Strict TS parser, declaration graph, library specs, external API models, CLI helpers (plus \code{tools/contracts/*.d.ts})\\
Pipeline regression cases & --- & 3,876 & 1,699 positive, 2,034 negative, 143 known incompleteness cases (valid programs currently rejected)\\
\bottomrule
\end{tabularx}
\caption{TScert implementation and regression footprint at release \code{v2.1.0} (commit \code{f4223912a}) \statuso{measured}.}\label{tab:codebase}
\end{table}

\section{Core Operational Model and Kinded Worlds}\label{sec:semantics}

This section summarizes the operational calculus into which TypeScript
lowers and the step-indexed kinded-world model that defines type
soundness.

\subsection{Operational Calculus}

TScert's soundness guarantees are stated over an untyped, call-by-value
operational calculus (\lean{Verification.Semantics.Calculus.Calculus})
modeling the supported subset of strict JavaScript. A heap
$h : \mathrm{List}\;\mathrm{Val}$ is an append-only store mapping each
allocated location $\ell \in \{0, \dots, |h|-1\}$ to its current
contents; fresh allocations append new locations without deallocating or
repurposing existing ones. Values fall into three categories:
\begin{itemize}[leftmargin=1.5em,itemsep=2pt]
\item \textbf{Scalars:} \code{null}, \code{undefined}, booleans, 64-bit
  IEEE-754 doubles \code{num(b)} (carrying bit pattern $b$), strings,
  bigints, and symbols.
\item \textbf{Objects:} an object value
  $\mathsf{objAt}(\mathit{fs}, d, \ell_{\mathsf{id}})$ pairs a fixed map
  $\mathit{fs}$ from property keys ($k ::= \mathsf{str}(s) \mid \mathsf{sym}(i)$)
  to mutable heap locations, an optional invocation descriptor $d$ (set
  to $\mathsf{absent}$ for plain objects, or carrying callable/typed-array
  metadata), and a unique identity location $\ell_{\mathsf{id}}$ (allocated
  so every object literal---including \code{\{\}}---has a distinct address
  for reference equality \code{===}). Five reserved internal keys store
  metadata---\code{[]} (array spine), \code{[[proto]]} (prototype link),
  \code{[[code]]} (closure/function code), \code{[[host]]} (enclosing
  receiver object for bound methods), and \code{[[uninitialized]]}
  (temporal dead-zone marker for uninitialized \code{let}/\code{const}
  bindings)---kept disjoint from JavaScript string keys via an injective
  escaping function (\lean{escapeKey}).
\item \textbf{Array and typed-array spines:} an array is an object whose
  \code{[]} field points to a mutable \emph{spine} location holding
  $\mathsf{arr}(\vec o)$, a sequence of optional element-cell locations
  where \code{none} represents a sparse hole. Separating the spine from
  the element cells lets the verifier distinguish shape-changing steps
  (\code{push}, \code{pop}, truncation) from in-place element writes
  (\code{a[i] = v}). Typed arrays (\code{Uint8Array}, \code{Int32Array},
  \dots) likewise carry a fixed-length view spine
  $\mathsf{viewSpine}(\mathit{fmt}, \vec\ell)$ with element format
  $\mathit{fmt}$. Raw spines live exclusively inside spine locations and
  never appear directly as JavaScript source values (\lean{isSourceVal}).
\end{itemize}

\paragraph{Reduction, control flow, and runtime tests.}
Every function, closure, method, and constructor lowers to a
control-flow graph descriptor $d = \mathsf{graph}(\dots)$ (or a
bound-function descriptor $\mathsf{bound}(f, r, \vec p)$ storing target
function $f$, bound \code{this} receiver $r$, and prepended arguments
$\vec p$), so calls execute directly over the same CFG representation
validated by the single pass. Deterministic left-to-right small-step
reduction $h, t \to h', t'$ (\lean{Step}) evaluates expressions, walks
\code{[[proto]]} chains on missing own keys, snapshots enumerable data
properties on object spreads, enforces ECMA-262's $2^{32}-1$ maximum
array length (throwing a fresh error object past it), and evaluates 18
runtime shape predicates (\lean{Tag}, covering \code{typeof},
\code{Array.isArray}, \code{===} under IEEE-754 \code{Number::equal},
truthiness, and \code{in}).

\subsection{Step-Indexed Kinded Worlds and Safety}

Following Appel and McAllester~\cite{appel2001indexed} and
Ahmed~\cite{ahmed2004semantics}, types denote step-indexed,
world-monotone value predicates $X_n(W, v)$ indexed by a step budget
$n \in \mathbb{N}$ and a \emph{kinded world} $W$.

\begin{definition}[Stratified kinded world and well-formed heap]\label{def:world}
To break the mutual circularity between worlds and storage contracts
that quantify over future worlds~\cite{ahmed2004semantics}, worlds are
stratified by step level $k \in \mathbb{N}$ via well-founded recursion:
a level-$k$ \emph{kinded world} $W \in \mathrm{World}_k$ maps each
allocated location $\ell < |W|$ to a pair $(\kappa, C)$ of a fixed
\emph{location role} $\kappa$ and a storage contract $C$ that inspects
worlds only at strictly smaller levels $j < k$ (uniformly in $j$, so
truncating $W$ to a lower level merely weakens $j$'s bound while
preserving every role):
\[
  \kappa \;\in\; \{\kF_k,\ \kC_k,\ \kE,\ \kS(\mathsf{array}),\ \kS(\mathsf{view}_L),\ \kI\},
\]
partitioning the heap into ordinary object properties ($\kF_k$,
carrying key $k$), heap-allocated mutable variable cells ($\kC_k$,
modeled as single-property cells under key \code{value} to box mutable
\code{let} variables captured by closures), array element cells
($\kE$), array spines ($\kS(\mathsf{array})$), fixed-length typed-array
view spines ($\kS(\mathsf{view}_L)$, $L \le 2^{53}-1$), and object
identity locations ($\kI$, holding \code{null} alone). World extension
$W \sqsubseteq W'$ preserves the role and contract of every existing
location while permitting fresh allocations. A heap $h$ satisfies $W$ at
budget $n$ (\lean{HeapOk}) when $|h| = |W|$, every location holds a
value of its role satisfying its contract at every strictly lower level
$j < n$, and every referenced location carries the role demanded by its
container (\lean{Shaped}, \lean{RefsOk}). \status{Proved: \lean{Worlds.lean}, \lean{Heaps.lean}}
\end{definition}

\needspace{14\baselineskip}
\begin{example}[Heap layout of an object and a sparse array]\label{ex:heap}
After executing \code{const o = \{ x: 1 \}; const a = [10, , 30];}, the
heap holds six locations whose roles come from Definition~\ref{def:world}:
\begin{center}\small
\begin{tabular}{@{}clll@{}}
\toprule
Location $\ell$ & Contents $h(\ell)$ & Role & Source meaning\\
\midrule
$0$ & $1$ & $\kF_{\code{x}}$ & property \code{o.x}\\
$1$ & \code{null} & $\kI$ & identity of \code{o}\\
$2$ & $10$ & $\kE$ & element \code{a[0]}\\
$3$ & $30$ & $\kE$ & element \code{a[2]}\\
$4$ & $\mathsf{arr}[\mathsf{some}\;2,\ \mathsf{none},\ \mathsf{some}\;3]$ & $\kS(\mathsf{array})$ & spine of \code{a} (hole at index~1)\\
$5$ & \code{null} & $\kI$ & identity of \code{a}\\
\bottomrule
\end{tabular}
\end{center}
Here \code{o} is $\mathsf{objAt}(\{\code{x} \mapsto 0\}, \mathsf{absent}, 1)$
and \code{a} is $\mathsf{objAt}(\{\code{[]} \mapsto 4\}, \mathsf{absent}, 5)$.
Reading \code{o.x} follows $\mathit{fs}(\code{x}) = 0$ to return
$h(0) = 1$. Writing \code{a[0] = 11} updates only element cell $2$
($h[2 := 11]$), leaving the spine at location~$4$ unchanged. Executing
\code{a.push(40)} appends a fresh element cell $6 \mapsto 40$ and
updates location~$4$ to
$\mathsf{arr}[\mathsf{some}\;2,\ \mathsf{none},\ \mathsf{some}\;3,\ \mathsf{some}\;6]$,
extending the spine while leaving all pre-existing element cells
($2, 3$) and object properties ($0$) untouched.
\end{example}

Kinded worlds build two foundational guarantees directly into the heap
model:
\begin{itemize}[leftmargin=1.5em,itemsep=2pt]
\item \textbf{Structural separation without aliasing proofs.}
  Because each location fixes its role and property key at allocation,
  a boxed mutable variable ($\kC_{\code{value}}$), an ordinary object
  property ($\kF_k$), an array element cell ($\kE$), and an array spine
  ($\kS$) occupy disjoint locations across all admissible transitions
  (for example, writing \code{o.value = 1} can never alter a
  closure-captured local \code{let} variable). Two object properties
  with distinct keys $f \neq g$ are likewise disjoint even on aliased
  receivers.
\item \textbf{Invariant storage contracts.}
  Every well-typed write respects its target location's contract,
  preserving all existing typing judgments regardless of aliasing.
  Mutable arrays and writable fields are invariant because their
  storage contracts constrain both reads and writes: in \code{shout}
  (Example~\ref{ex:three}c), \code{xs}'s spine commits its element
  cells ($\kE$) to the contract \code{string}, whereas
  \code{ys: (string | number)[]} demands cells admitting
  \code{string | number}, so invariance rejects the aliasing assignment
  \code{const ys = xs} before \code{ys.push(1)} can violate \code{xs}'s
  contract. A field annotated \code{@stable} on a \code{readonly}
  property carries a singleton contract admitting only its initial
  value, making it immutable across every admissible transition.
\end{itemize}

\begin{definition}[Step-indexed safety]\label{def:safety}
A closed term $t$ is \emph{safe at type $A$ for $n$ steps} under world
$W$ and heap $h$, written $\mathrm{Safe}_{n,W}(A; h, t)$ (\lean{Safe}),
when for every $j < n$ and reachable configuration $h, t \to^j h', t'$:
either $t'$ is a value inhabiting $A$ in a future world $W' \sqsupseteq W$
at budget $n - j$ with $\mathrm{HeapOk}_{n-j}(W', h')$; or $t'$ raises an
exception inhabiting the \emph{built-in exception family}
(\lean{builtinExc}: any JavaScript source value obeying the built-in
prototype invariants, matching JavaScript's ability to \code{throw}
arbitrary values while keeping \code{catch} handlers well-typed at
\code{unknown}); or $t'$ takes another step. Graph safety
$\mathrm{SafeGraph}_{n,W}(P, R; h, s)$ lifts this property to a
control-flow graph $P$, expected return type $R$, and machine state $s$.
\status{Proved: \lean{Safety.lean}, \lean{ControlFlow.lean}}
\end{definition}

\section{Positive Recursive Types and Parameterized Equations}\label{sec:types}

TypeScript's structural type system combines unions, intersections,
literal singletons, discriminated objects, optional properties, index
signatures, tuples, rest parameters, classes, and non-regular generic
interfaces. TScert models these through a \emph{positive} type language
over parameterized recursive equations.

\subsection{Positive Formulas and Value-Shape Clauses}

In TScert's core type representation, a \emph{type graph} $G : i \mapsto P_i$
maps each finite node label $i$ to a \emph{positive body} $P_i$---a
formula built from union ($\lor$) and intersection ($\land$), without
negation, over atomic \emph{value-shape clauses} $c$ whose nested
positions (field types, element types, arrow domains and codomains)
hold types $A$. A \emph{type} $A$ is a finite union of labels, and
normalization reduces every positive body $P$ to a \emph{normal body}
$N$, a flat union of clauses with all intersections eliminated:
\[
  A ::= \bot \mid i \mid A \lor A,
  \qquad
  P ::= \bot \mid c(A,\dots) \mid P \lor P \mid P \land P,
  \qquad
  N ::= \bot \mid c(A,\dots) \mid N \lor N.
\]
Every clause $c$ other than \code{top} (all machine values) and
\code{source} (all JavaScript source values) inhabits a unique outer
runtime shape $\mathsf{shape}(c)$:
\begin{itemize}[leftmargin=1.5em,itemsep=1pt]
\item \textbf{Primitives, singletons, tag sets, and safe integers:}
  \code{nul}, \code{undef}, \code{bool}/\code{boolLit},
  \code{num}/\code{numLit}, \code{int} (IEEE-754 safe integers
  $|z| \le 2^{53}-1$, surface type \code{SafeInt}),
  \code{str}/\code{strLit}, \code{bigint}/\code{bigintLit},
  \code{symbol}/\code{symbolLit}, and finite tag sets
  $\mathsf{numIn}(S)$, $\mathsf{strIn}(S)$ for compact representation
  of large tagged unions such as compiler AST node kinds.
\item \textbf{Records, dictionaries, and methods:}
  A record clause $\mathsf{Rec}(\vec\varphi; \psi; \omega; \mu; \beta; \theta)$
  (\lean{Ref}) combines invariant writable storage positions
  $\vec\varphi$ (each annotated with a storage role $\mathsf{field}$,
  $\mathsf{cell}$, or $\mathsf{arraySpine}$), covariant readonly views
  $\psi$, optional fields $\omega$, receiver-relative methods $\mu$ (in
  the self-application semantics of Abadi and
  Cardelli~\cite{abadi1996theory}, where reading \code{o.m} and calling
  with receiver \code{o} is typed without promising anything for an
  unrelated receiver), own-key bounds $\beta$ (for exact object literals
  and key exclusion), and \code{@stable} keys $\theta$. Dictionary
  clauses \code{dict} add readonly and writable index signatures over
  string, numeric, or symbol key classes.
\item \textbf{Collections, callables, constructors, and packs:}
  Array spines (\code{list}) carrying tuple/element contracts, typed
  arrays (\code{view}), fixed/variadic function arrows (\code{arrs}),
  callable objects carrying both call signatures and properties
  (\code{callable}), class constructors (\code{ctors}), and
  argument-list families (\code{pack}) for rest/spread calls.
\end{itemize}

Clause normalization reduces every positive body $P$ to a normal body
$N$ by distributing $\land$ over $\lor$ and computing pairwise clause
intersections via a meet operation proved both sound and complete
(\lean{meet\_sound}, an equivalence $\leftrightarrow$): clauses with
distinct outer shapes meet at $\bot$, while clauses of the same shape
combine their constraints (for example, intersecting two record clauses
merges their fields and views). Unlike set-theoretic semantic
subtyping~\cite{frisch2008semantic}, TScert deliberately omits negation
and rejects the arrow-intersection distribution law
$(A \to B) \land (A \to C) \le A \to (B \land C)$: in a stateful model
with allocation, a function that allocates a fresh cell can satisfy both
arrows separately by choosing different cell contracts without
satisfying their intersection simultaneously. Subtyping between normal
bodies $N$ therefore uses clause-to-clause rules (\lean{Covers.sound})
validated via finite coinductive certificates (\lean{checkUsing\_sound})
over a pair table $\Gamma_{\mathrm{co}}$~\cite{amadio1993subtyping,brandt1998coinductive},
with structure-directed candidate pruning by outer shape and literal
discriminants.

\begin{example}[Normalization and stateful arrow intersection]\label{ex:norm}\leavevmode
\begin{enumerate}[leftmargin=1.5em,itemsep=2pt,topsep=2pt]
\item \textbf{Positive normalization.}
  Intersecting \code{\{ a: number \}} with
  \code{\{ a: number; b: string \} | null} distributes $\land$ over
  $\lor$: the \code{null} arm collapses to $\bot$ (distinct outer
  shapes: record versus \code{nul}), and the two record clauses meet
  into a single record clause \code{\{ a: number; b: string \}}.
\item \textbf{Why $(A \to B) \land (A \to C) \not\le A \to (B \land C)$.}
  Consider \code{const f = () => (\{ x: 0 \});}. To witness
  \code{() => \{ x: number | string \}}, the proof assigns the fresh
  cell \code{x} the invariant world contract \code{number | string}; to
  witness \code{() => \{ x: number | boolean \}}, the proof assigns it
  the contract \code{number | boolean}. No single world contract can
  satisfy both invariant requirements at once---indeed, the intersection
  \code{\{ x: number | string \} \& \{ x: number | boolean \}} is
  uninhabited---so \code{f} satisfies both arrows separately without
  inhabiting their distributed intersection.
\end{enumerate}
\end{example}

\subsection{Non-Regular Generic Types and Flattened Promises}

Generic interfaces such as \code{Promise<T>} are \emph{non-regular}:
unfolding \code{Promise<number>} via \code{catch<R>} produces
\code{Promise<number | R>}, whose own \code{catch<R'>} yields
\code{Promise<number | R | R'>}, expanding infinitely many distinct
subtrees~\cite{solomon1978type} so no finite unfolded graph presents
them. TScert generalizes Section~\ref{sec:types}'s finite label graphs
by representing each declaration as a contractive \emph{parameterized
type equation} $D\langle\alpha_1,\dots,\alpha_n\rangle = \tau_D$
(finite regular types are the nullary case $n = 0$, while generic
declarations unfold on demand):
\[
  \tau \;::=\; \alpha \;\mid\; D\langle\tau_1,\dots,\tau_n\rangle \;\mid\;
  c(\tau_1,\dots,\tau_k) \;\mid\; \tau\lor\tau \;\mid\; \tau\land\tau \;\mid\; \bot.
\]
Contractiveness places every recursive application beneath a
step-indexed constructor, guaranteeing a unique fixed point via Banach's
contraction principle~\cite{nakano2000modality,birkedal2012first}.
Lean mechanizes the core metatheory---free-variable support, congruence,
and capture-avoiding substitution
($\sem{\tau}^{\eta[\vec\alpha\mapsto\sem{\vec\sigma}^\eta]} = \sem{\tau[\vec\sigma/\vec\alpha]}^\eta$
under type-parameter environment $\eta$)---and validates subtyping via
decidable kernel $F_{<:}$ comparison for quantified
signatures~\cite{pierce1994bounded} and finite parametric coinductive
assumptions
$\forall\vec\alpha\vec\beta.\,\Pi_a \Rightarrow D\langle\vec\alpha\rangle \le D'\langle\vec\beta\rangle$
under subtyping premises $\Pi_a$ (since general inclusion for expanding
definitions is undecidable by reduction from simple-language
inclusion~\cite{friedman1976inclusion}). For instance, a readonly linked
list equation
$\mathsf{RList}\langle\alpha\rangle = \{\code{readonly head}: \alpha;\ \code{readonly tail}: \mathsf{RList}\langle\alpha\rangle \lor \code{null}\}$
is shown covariant via the single parametric assumption
$\forall\alpha\,\beta.\; (\alpha \le \beta) \Rightarrow \mathsf{RList}\langle\alpha\rangle \le \mathsf{RList}\langle\beta\rangle$.
Generic function and class bodies are verified once polymorphically over
all admissible type-parameter instantiations, following Reynolds's
parametricity principle~\cite{reynolds1983types}.

\paragraph{Soundness of flattened promises.}
In JavaScript (ECMA-262~\cite{ecma262}), \code{Promise.resolve} and
\code{await} unwrap \emph{thenables} (objects with a \code{.then}
method) recursively, so a native \code{Promise<Promise<T>>} cannot
exist at runtime: instantiating a generic \code{Promise<T>} at a
thenable breaks parametricity. For example,
\code{function wrap<T>(x: T): Promise<T> \{ return Promise.resolve(x); \}}
returns a \code{Promise<number>} resolving to \code{1}---not a nested
promise---when \code{T} is instantiated to \code{Promise<number>}.
TScert enforces two erased bounds on type parameters used with promises:
\code{Awaitable} requires a well-defined \code{await} observation type,
and \code{Resolvable} additionally excludes thenables so
\code{Promise<T>} never flattens; \code{await} on non-promise objects
is rejected.

\section{Single-Pass Checking, Tolerant Frames, and Soundness}\label{sec:pass}

\subsection{Tolerant Frames: Heap-Fact Preservation Without Ownership}

Storage contracts in a world persist automatically, whereas auxiliary
heap facts---such as array lengths ($i < \len{\mathit{xs}}$), array
density ($\mathsf{Dense}$), read links ($o.f \mapsto v$), and quantified
element bounds---can be invalidated by mutation. Because TypeScript has
no ownership type system, TScert frames heap facts using \emph{tolerant
frames}~\cite{tscert-tf} (\lean{Verification.Semantics.Footprints},
\lean{Verification.Semantics.Framing}).

A \textbf{change} $\delta \in \Delta$ is a reflexive, transitive binary
relation on a location's contents parameterized by the entry heap length
$b$ (so newly allocated cells are identified by $\ell \ge b$). Changes
form a cumulative six-element chain ordered by relation inclusion---each
level permits every transition of the levels below it
(\lean{Change.Holds.refl}, \lean{.mono}, \lean{.trans}):
\[
  \keep \;\sqsubseteq\; \init \;\sqsubseteq\; \scalar \;\sqsubseteq\;
  \extend \;\sqsubseteq\; \grow \;\sqsubseteq\; \any.
\]
Specifically: $\keep$ permits no change ($v' = v$); $\init$ adds
initializing a \code{null}/\code{undefined} location to any non-spine
value; $\scalar$ adds overwriting any scalar (non-object, non-spine)
value with any non-spine value; $\extend$ adds appending fresh element
cells ($\ell \ge b$) to the end of an array spine (\code{push}); $\grow$
adds any non-shrinking, dense-prefix-preserving spine update whose newly
added cells are fresh ($\ell \ge b$, such as filling holes or extending,
Example~\ref{ex:frame}(2)); and $\any$ permits arbitrary
contract-respecting writes.

A \textbf{region} $r$ selects a set of heap locations relative to the
current local environment $\rho$ and heap $h$:
\begin{itemize}[leftmargin=1.5em,itemsep=1pt]
\item \emph{Class regions} select locations by kind: $\val$ (all value
  locations: object fields, boxed cells, and array elements), $\st$ (all
  array spines), $\vw$ (all typed-array view spines), and $\reg{all}$
  (every allocated location).
\item \emph{Path regions} follow a field path $\pi$ rooted at a local
  variable: $\pi.f$ (field $f$ of $\pi$), $\pi.\fld$ (all fields of
  $\pi$), $\pi.\reg{spine}$ (the array or view spine of $\pi$),
  $\pi.\reg{cells}$ (the element cells of $\pi$), and
  $\pi.\reg{elemSpines}$ (the spines of nested arrays stored inside
  $\pi$).
\end{itemize}
A \textbf{footprint} $\Phi$ pairs regions with changes. In TypeScript, a
function's effect specification is written using the single unified
erased return wrapper \code{Effects<P, T>} (which TypeScript reads as
\code{T}), mapping surface keys \code{values} $\to \val$,
\code{fields} $\to \fld$, \code{spines} $\to \st$,
\code{views} $\to \vw$, \code{"xs[*]"} $\to \mathit{xs}.\reg{spine}$,
declared object-graph reach \code{"p.**"}, and per-module confined state
\code{"@state"}; uncovered locations default to $\keep$ unless an
explicit \code{else:} change is given, and higher-order functions bound
and forward effect variables via \code{E extends AtMost<P>} and
\code{Join<E, P>}.
Dually, an assertion's \textbf{support} $S$ pairs the regions it reads
with the maximum change each tolerates (for example,
$i < \len{\mathit{xs}}$ tolerates $\mathit{xs}.\reg{spine} : \grow$,
whereas $\len{\mathit{xs}} \le n$ requires
$\mathit{xs}.\reg{spine} : \keep$).

\begin{theorem}[Tolerant Frame Theorem]\label{thm:frame}
Let $S$ support assertion $P$ (\lean{Footprints.Supports}), let $q$ be a
sound separation query at local environment $\rho$ and heap $h$
(\lean{SepQuery.Sound}), and let $\Phi$ respect $S$ under $q$:
\[
  \forall (r : \delta) \in S.\; \forall (r' : \gamma) \in \Phi.\quad
  \gamma \sqsubseteq \delta \;\lor\; q(r, r').
\]
Then every admissible transition $h \to h'$ satisfying $\Phi$ preserves
$P$: $P(h) \implies P(h')$.
\status{Proved: \lean{respect\_sound}, \lean{frame\_step}, \lean{frame\_box}}
\end{theorem}

The separation query $q$ (\lean{SepEvidence.query\_sound}) combines
three sound mechanisms: location-kind disjointness (from kinded worlds),
allocation freshness (locations allocated at or above a heap mark are
disjoint from pre-existing typed fields), and tracked separation facts
(disjoint array spines, object fields, and nested element spines).
On normal return, a footprint without the optional \code{onThrow: true}
flag frames only the normal edge; on an exceptional edge, handler states
retain only heap-free facts unless the callee's exceptional footprint is
certified.

\begin{example}[Tolerant framing on \code{stale} versus a potentially aliased append]\label{ex:frame}\leavevmode
\begin{enumerate}[leftmargin=1.5em,itemsep=2pt,topsep=2pt]
\item \textbf{Dropping a stale length (\code{stale}, Example~\ref{ex:three}a).}
  \code{const n = xs.length} records $n = \len{\mathit{xs}}$ with support
  $\{\mathit{xs}.\reg{spine} : \keep\}$. The call \code{xs.pop()} has
  footprint $\{\mathit{xs}.\reg{spine} : \any\}$. Because
  $\any \not\sqsubseteq \keep$ and $\mathit{xs}.\reg{spine}$ is not
  disjoint from itself, Theorem~\ref{thm:frame} drops $n = \len{\mathit{xs}}$,
  so \code{xs[n - 1]} has type \code{string | undefined} and fails the
  \code{string} return obligation.
\item \textbf{Preserving a lower bound under possible aliasing.}
  Given \code{xs: string[]}, \code{out: string[]}, and
  $n \le \len{\mathit{xs}}$, consider copying into \code{out} when
  \code{out} may alias \code{xs}:
  \code{for (let j = 0; j < n; j++) out.push(xs[j]);}.
  Each \code{out.push(...)} has spine change
  $\{\mathit{out}.\reg{spine} : \extend\}$ (appending one fresh cell).
  Because $n \le \len{\mathit{xs}}$ has support
  $\{\mathit{xs}.\reg{spine} : \grow\}$ and $\extend \sqsubseteq \grow$,
  Theorem~\ref{thm:frame} preserves $n \le \len{\mathit{xs}}$ (and hence
  $j < \len{\mathit{xs}}$) even when \code{out === xs}, requiring no
  aliasing proof.
\end{enumerate}
\end{example}

\subsection{Safe-Integer Linear Arithmetic and Bounds}

JavaScript numbers are IEEE-754 binary64 doubles, where integer
arithmetic is exact inside $[-M, M]$ ($M = 2^{53}-1$, clause
\code{int} / \code{SafeInt}). TScert carries an integer fact store
(\lean{IndexFact}) over linear terms naming safe-integer values, array
lengths ($\le 2^{32}-1$), typed-array view lengths ($< 2^{53}$), UTF-16
string lengths ($\le 2^{53}-1$), 32-bit bitmask projections, and
\code{old(t)} entry-state terms.

Linear entailment is validated by checked linear certificates
(\lean{Linear.check\_sound}: positive combinations with integer floor
division, disequality tightening, and absurdity) produced by
Fourier--Motzkin elimination. Binary arithmetic and bitwise rules
(\code{+}, \code{-}, \code{*}, \code{>>}, \code{<<}, \code{\&},
\code{|}, \code{\^}) are defined as proved data tables
(\lean{ArithmeticRules.rules\_sound}). Beyond plain linear inequalities,
\lean{IndexFact} supports guarded disjunctions, quantified interval
facts (\code{forall i in xs: ...}), term-indexed element facts
(\code{fits[c.segment].length}), read links tying locals to field
reads, and two-state \code{@ensures} postconditions with \code{old(...)}.
An indexed read \code{xs[i]} or \code{xs[i]!} verifies in bounds when
the pass derives $i : \code{SafeInt}$, $0 \le i < \len{\mathit{xs}}$,
and density/presence at $i$.

\begin{example}[Linear bounds and safe-integer checking on \code{total}]\label{ex:total}
In \code{total} (Example~\ref{ex:three}b), initializing \code{let i = 0}
establishes $i : \code{SafeInt}$ and $0 \le i$. The loop guard
\code{i < xs.length} adds $i \le \len{\mathit{xs}} - 1$, where every
array spine satisfies $\len{\mathit{xs}} \le 2^{32}-1$. Because
\code{string} excludes \code{undefined}, the source type \code{string[]}
forbids holes (every index below $\len{\mathit{xs}}$ holds a present
element cell), so \code{xs[i]} has type \code{string} and
\code{xs[i].length} verifies with no runtime guard. The accumulator
\code{n += xs[i].length} only requires \code{n : number} (IEEE-754
addition never gets stuck even past $2^{53}$), while \code{i++}
preserves $i : \code{SafeInt}$ because Fourier--Motzkin certifies
$0 \le i + 1 \le \len{\mathit{xs}} \le 2^{32}-1 < 2^{53}-1$.
\end{example}

\subsection{The Single Forward Pass}

\lean{SinglePass.lean} validates each control-flow graph in a single
topological walk modulo loop-head cuts. At every program point, the
pass maintains an abstract state consisting of (i)~a map from local CFG
slots to immutable \emph{stable value names} (assigned once where a
binding is introduced) and (ii)~a finite fact store of six atom
kinds---storage-cell types, value types, field read links
($o.f \mapsto v$), array-element facts, linear index facts, and
separation facts---indexed by the value names each atom mentions.

At each CFG node, \lean{SinglePass} consumes the untrusted Stage~3
proposals (expression types, generic instantiations, and callee
footprints) and validates the step against the proved expression rules
using only the facts touching the step's operands, applying
Theorem~\ref{thm:frame} to drop facts invalidated by writes or calls.
Field reads whose live read link already maps $o.f \mapsto v$ reuse the
existing name $v$ (proved deterministic in \lean{link\_read\_value}),
and facts over field paths are canonicalized through active read links
so path-level and local-level assertions stay synchronized. At
control-flow merges, incoming states are joined by keeping facts common
to all predecessors (allocating fresh names for slots whose incoming
names differ); unreachable branches collapse to $0 \le -1$. At each
loop head (cut), the pass checks that every entry edge and back-edge
entails the Stage~5 proposed loop-head invariant, while the loop body
proceeds from that invariant alone. To keep fact-store sizes bounded on
large functions, once a value name passes its last live read, any linear
inequalities mentioning it are restated through live read links and
projected out via Fourier--Motzkin variable elimination before dropping
the name (\lean{Store.drop}). Graph-level soundness
(\lean{run\_sound\_single\_pass}) proves that passing every node and
edge guarantees \lean{SafeGraph}, declared footprints, postconditions,
framing and separation bounds, and stated assertions.

\begin{example}[Read links and loop-head checking in \lean{SinglePass}]\label{ex:singlepass}
Consider summing through a cached field reference:
\begin{lstlisting}[language=TypeScript]
export function sumWidths(p: { widths: number[] }): number {
  const w = p.widths;
  let s = 0;
  for (let i = 0; i < w.length; i++) s += p.widths[i];
  return s;
}
\end{lstlisting}
Reading \code{const w = p.widths} assigns a fresh stable name $v_w$ to
slot \code{w} and inserts the read link $p.\code{widths} \mapsto v_w$.
Stage~5 proposes the loop-head invariant
$i : \code{SafeInt} \land 0 \le i \land (p.\code{widths} \mapsto v_w)$,
which \lean{SinglePass} verifies on the entry edge. Inside the loop,
\code{i < w.length} adds $i < \len{v_w}$; because the read link is live,
evaluating \code{p.widths} reuses $v_w$ directly, so \code{p.widths[i]}
discharges in bounds without re-checking \code{p.widths.length}. No step
writes to $p.\code{widths}$, so the back-edge re-establishes the
invariant and the loop verifies in one pass.
\end{example}

\subsection{The Headline Soundness Theorem}\label{sec:theorem}

Acceptance along the verifier CLI's per-SCC checking path
(\lean{UnitCheck.unitResult}) is captured directly by the inductive
predicate \lean{UnitAccepted}. Every elaborated verification unit
(\lean{FunctionPlan}) passes through a single exhaustive certifying
conversion (\lean{FunctionPlan.certify}) into \lean{CertifiedPlan}, so
adding any new unit form fails Lean compilation until both its checker
and soundness proof are supplied.

\begin{theorem}[CLI Unit Soundness and Replay]\label{thm:headline}\leavevmode
\begin{enumerate}[leftmargin=1.5em,itemsep=2pt]
\item \textbf{Per-SCC unit soundness} (\lean{SourceClaimJson.PassUnit.unitAccepted\_sound}):
  for any file $f$ and SCC unit index $i$,
  \[
    \mathrm{UnitAccepted}(f, i) \;\Longrightarrow\; \mathrm{PassUnitSafe}(f, i).
  \]
  Every member function and nested closure in the accepted SCC satisfies
  \lean{RequestSafe}: for every admissible type-parameter assignment,
  conforming input environment and root references, and well-formed
  kinded heap under an admissible world, execution
  satisfies \lean{SafeGraph} together with its declared effect
  specification, freshness, two-state postcondition, framing and
  separation bounds, and program-point assertions.
\item \textbf{Cache replay soundness} (\lean{replayedUnit\_sound}):
  under SHA-256 collision resistance on canonical serialized inputs
  (\lean{UnitInput.wire}), a replayed accepted \lean{UnitOutput}
  establishes \lean{UnitAccepted} and \lean{PassUnitSafe} for the exact
  requesting unit.
\item \textbf{Cross-SCC DAG composition} (\lean{sccDag\_safe},
  \lean{sccDag\_units\_safe}):
  composing certified SCC units whose module interfaces match across an
  acyclic dependency graph preserves safety across every import edge.
\end{enumerate}
\status{Proved in Lean; \lean{Verification.Tests.AxiomCheck} confirms standard axioms only}
\end{theorem}

\section{Trust Surface and Source/Host Boundaries}\label{sec:trust}

A foundational theorem is only as trustworthy as the boundary between
its formal premises and real JavaScript execution. TScert makes its
entire trusted computing base (TCB) explicit across six layers
\statusc{Audited / TCB}:

\begin{enumerate}[leftmargin=1.5em,itemsep=2pt]
\item \textbf{Front-end parsing and TypeScript resolution.}
  The front end (\code{tools/}) is trusted to parse strict TypeScript
  faithfully, enforce the supported-language boundary, resolve symbols
  via TypeScript's checker, evaluate type-level computations
  (\code{keyof}, mapped/conditional types), and analyze regex literal
  capture shapes (differential-tested against Node).
\item \textbf{AST-to-calculus lowering and JSON decoding.}
  Lean's lowering (\lean{Lowering.lean}) and strict JSON decoders are
  trusted to preserve JavaScript evaluation order, lexical scoping,
  separation between boxed mutable variable cells and ordinary object
  properties, annotation semantics, and the untrusted definite-assignment
  and capture flow analyses used during lowering. Automated schema tests
  check field-name equality across TypeScript and Lean, and adversarial
  controls (\code{tests/single-pass-controls.mts}) verify that malformed
  or tampered AST inputs are rejected.
\item \textbf{Operational calculus agreement with ECMA-262.}
  The calculus's IEEE-754 arithmetic, bitwise ops, string/prototype
  rules, and exception semantics are trusted to match JavaScript
  (ECMA-262~\cite{ecma262}), checked by Lean execution tests
  (\lean{ExecutionModelTests}) and 866 Node executions
  (\code{tests/node-runs.mts}) verifying that runtime-unsound negative
  cases and native-contract counterexamples fail as modeled under Node.
\item \textbf{Lean~4 kernel, compiler, and binary.}
  TScert trusts Lean~4's kernel, compiler (\code{@[csimp]} runtime
  replacements are proved equal and checked by \lean{AxiomCheck}), and
  the compiled verifier binary.
\item \textbf{External, library, async-intrinsic, and host contracts.}
  Callers and unverified imports are assumed to inhabit their declared
  contracts; standard-library prototypes (\code{Object}, \code{Array},
  \code{Function}, \code{String}, \code{Promise}) are assumed unmodified;
  three internal async-lowering intrinsics (\code{\%Await\%},
  \code{\%AsyncReturn\%}, \code{\%AsyncComplete\%}) model \code{await}
  resumption and \code{async}-function promise settlement at declared
  signatures until a proved asynchronous entry judgment replaces them;
  and built-in, Node, and DOM APIs enter exclusively through
  \emph{audited library specifications}---hand-reviewed declarative
  \code{.d.ts} contracts (\code{tools/contracts/*.d.ts}) tightening
  TypeScript's shipped \code{.d.ts} declarations (replacing \code{any}
  and adding mutation effects and length postconditions), pinned by
  text hash to the upstream declarations and collecting only the exact
  intrinsics a file uses. For example, \code{Array.prototype}
  specifications model \code{push} with effect
  $\{\mathit{this}.\reg{spine} : \extend\}$ and postcondition
  $\len{\mathit{this}} \ge \code{old}(\len{\mathit{this}})$, while
  \code{pop} carries $\{\mathit{this}.\reg{spine} : \any\}$ (directly
  powering Example~\ref{ex:frame}).
\item \textbf{Cache replay integrity.}
  Cached verification results assume sound content-key completeness for
  declared executable modules and sandboxed dependency tracking (tested
  by \code{tests/stage-store.mts} and \code{tests/observed-stages.mts}).
\end{enumerate}

\paragraph{Tagged external API models.}
Real-world TypeScript programs---including TScert's own front end---call
rich external libraries with hundreds of discriminated object types
(such as TypeScript's AST \code{Node} hierarchy). TScert models such
APIs as \emph{host-object families}: declarative \code{.d.ts} overlays
paired with a hash-pinned \code{.audit.json} lockfile
(\code{dev/host-audit.mts}) encoding compact tag-set unions
(\code{numIn}/\code{strIn}), generated type-guard tables, and
\code{@stable} immutable-member invariants. For TypeScript~7's compiler
API, automated runtime audit suites check the pinned package against its
model: package digest, enum values, guard-to-tag equivalence, AST node
property presence across a real corpus, member stability, and absence of
hidden accessors on open property reads.

\paragraph{Enforced language boundary.}
Rather than silently erasing unsupported constructs to \code{unknown} or
\code{any}, TScert enforces an explicit rejection table at parse and
lowering time. Excluded constructs include \code{any},
\code{eval}/\code{with}, arbitrary \code{Object.getPrototypeOf},
proxies/getters on plain data records, and unmodeled exotic
metaprogramming. Adversarial controls
(\code{tests/single-pass-controls.mts}) independently verify that
corrupted inference proposals are rejected, and mutation-testing builds
(\code{tests/single-pass-mutations.mts}) inject opt-in faults into
individual checker rules to confirm that the control suite catches
weakened checks.

\section{Empirical Evaluation and Verification Experience}\label{sec:eval}

We evaluate TScert's single proved verifier at release \code{v2.1.0}
(commit \code{f4223912a}, December 2026) on two real, non-trivial
TypeScript codebases totaling over 58\,kLOC: TScert's own compiler-API
front end (Section~\ref{sec:census}) and the Pretext text-layout library
(Section~\ref{sec:pretext}), alongside its regression suite
(Section~\ref{sec:suite}).

\subsection{Self-Verification of TScert's Front End (\texorpdfstring{\code{tools/}}{tools/})}\label{sec:census}

TScert's first benchmark is verifying its own TypeScript front end
(the pinned \code{tools/} census corpus at commit \code{c9a8cfafc}:
61~modules, 48,598~LOC total), a complex real-world codebase performing
AST traversal, declaration-graph resolution, type computation, JSON
encoding/decoding, compiler-process IPC, and regex shape analysis.

\paragraph{Coverage methodology.}
TScert's coverage harness (\code{dev/census.mts}) verifies every module
in a directory through the proved verification pipeline and reports two
explicitly separated metrics:
\begin{itemize}[leftmargin=1.5em,itemsep=1pt]
\item \textbf{Per-function modular coverage:} the fraction of named
  top-level function declarations whose own SCC unit is accepted by
  \lean{unitAccepted\_sound} against declared/certified module
  interfaces.
\item \textbf{Statement coverage:} the fraction of executable source
  statements (weight~1 per statement before lowering) owned by verified
  units.
\end{itemize}
Transitive whole-closure coverage (requiring every transitive dependency
and module initializer to verify) is structurally blocked for any
function depending transitively on the four audited host-boundary
wrappers (Table~\ref{tab:wrappers}), so TScert's release benchmark
metric is per-function modular coverage over verifiable code.

\paragraph{Results at \code{v2.1.0}.}
At release \code{v2.1.0} (commit \code{f4223912a}, December 2026,
\statuso{measured} on the pinned \code{c9a8cfafc} corpus):
\begin{itemize}[leftmargin=1.5em,itemsep=1pt]
\item \textbf{100\% of verifiable code passes proved modular verification:}
  all \textbf{48,094 lines} across \textbf{57 verifiable modules},
  comprising \textbf{1,178 top-level functions} and \textbf{26,583 of
  26,583 verifiable statements} (1,753 units; 53.73G deterministic Lean
  heartbeats). CI enforces 100\% coverage on \code{main} and supports
  opt-in pull-request runs.
\item \textbf{Four audited host-boundary wrappers} account for the
  remaining \textbf{504 lines} and \textbf{19 of 1,197 top-level
  functions} (1.04\% of the 48,598~LOC corpus).
\end{itemize}

\paragraph{Annotation overhead and verification cost.}
Verifying type safety across the 48,094~LOC verifiable front end
requires light specification overhead (\statuso{measured}):
\textbf{zero JSDoc specification tags} (\code{@requires},
\code{@ensures}, \code{@invariant}, \code{@representation},
\code{@stable}, \code{@callbackRequires}), \textbf{zero}
\code{SafeInt}, \code{Dense}, \code{Fresh}, \code{AtMost}, or
\code{Join} annotations, and \textbf{502 \code{Effects} annotations}
($\approx 0.43$ per function, or 1 per 96~LOC). Each unit runs under a
60\,s per-stage timeout: single-file checks finish in seconds, warm
cache replays complete in seconds, the 3,876-case regression suite runs
across parallel CI workers in minutes, and a full cold census over all
61 front-end modules completes in CI within sharded 90-minute jobs
(systematic single-machine wall-clock benchmarking is left to future
work).

\begin{table}[t]
\centering\small
\begin{tabularx}{\textwidth}{@{}lr>{\raggedright\arraybackslash}X@{}}
\toprule
Host-boundary wrapper & LOC & Unmodeled runtime operation confined \& audited contract\\
\midrule
\code{tools/client-prototype.mts} & 235 & Prototype method wrapping (\code{Object.getPrototypeOf}), private client inspection, \code{new API(...)}, and namespace export snapshots on TypeScript~7's synchronous IPC compiler client.\\
\code{tools/module-hooks.mts} & 150 & Node \code{node:module} \code{registerHooks} resolution/load hooks (exposed to arbitrary third-party hooks and tracing channels).\\
\code{tools/child-output.mts} & 73 & \code{child\_process.spawn} stdout collection (defending against diagnostics-channel tampering and returning plain \code{Promise<ChildOutput>}).\\
\code{tools/extern-runtime.mts} & 46 & V8 lazy \code{Error.stack}/\code{cause} accessors and \code{Object.getOwnPropertyDescriptor} / \code{Reflect.ownKeys} reflection.\\
\midrule
\textbf{Total host boundaries} & \textbf{504} & \textbf{19 functions (callers verify mechanically against minimal signatures)}\\
\bottomrule
\end{tabularx}
\caption{The four audited host-boundary wrappers in \code{tools/} at release \code{v2.1.0} (commit \code{f4223912a}) \statuso{measured} \statusc{Audited / TCB}.}\label{tab:wrappers}
\end{table}

\paragraph{Triage policy for verifier rejections.}
Achieving 100\% verifiable coverage without weakening soundness required
a strict engineering policy. Every rejection of TScert's own code is
resolved by the first applicable option: (1)~\emph{Language support}
(add a general proved rule or reviewed contract), (2)~\emph{Runtime
check} (validate the property dynamically where sound under mutation),
(3)~\emph{Bug fix} (repair a genuine latent defect exposed by the
rejection), (4)~\emph{Equivalent refactor} (replace a rare costly idiom
with an observationally equivalent form, recorded explicitly),
(5)~\emph{Audited host-boundary wrapper} (confine an unmodeled host
operation to a minimal audited module, Table~\ref{tab:wrappers}),
(6)~\emph{Local trusted exemption} (unused in \code{tools/}), or
(7)~\emph{Dedicated Lean proof}.

\paragraph{Defects surfaced in TScert's own code.}
Self-verification exposed real latent type-safety bugs inside
\code{tools/} that \code{tsc --strict} accepted silently, including:
\begin{itemize}[leftmargin=1.5em,itemsep=2pt]
\item \textbf{Sparse arrays from unrestricted \code{Array.prototype.map} callbacks:}
  helpers such as \code{t.args.map(a => go(a))} assumed a dense result
  while accepting arbitrary callbacks \code{go}; a callback invoking
  \code{t.args.pop()} leaves a hole in the returned array and crashes
  subsequent property reads with \code{TypeError} under Node. Annotating
  \code{go} with \code{Effects<\{ values: "any"; spines: "grow" \}, T>}
  discharges the obligation statically without runtime overhead.
\item \textbf{Unsafe \code{instanceof Error} / subclass assumptions:}
  in \code{tools/thrown.mts}, \code{thrown instanceof Error} does not
  guarantee a string \code{message} (an object inheriting from
  \code{Error.prototype} may carry a non-string field or getter), nor
  does \code{instanceof} on a custom error subclass guarantee
  initialized own fields on an object created via
  \code{Object.create(Sub.prototype)}. Repairing the error-extraction
  helper replaced these assumptions with safe property checks and an
  internal \code{WeakMap} registry.
\end{itemize}

\subsection{Static Bounds Verification on Pretext (Unified Proved Verifier)}\label{sec:pretext}

To stress-test TScert's framing, effect polymorphism, and arithmetic
rules on performance-critical, mutation-heavy third-party code, we
applied TScert's single proved verifier to \textbf{Pretext}~\cite{pretext},
a pure TypeScript text-measurement and line-layout engine (9,669~LOC
across 12 library modules plus 135~LOC in 2 generated Unicode/break-table
data files, 9,804~LOC total) characterized by parallel arrays, packed
\code{Uint8Array}/\code{Int32Array} tables, stateful cursors, lazy
module-private caches, and higher-order line walkers invoking user
callbacks.

\paragraph{Effect polymorphism and confined state in proved \lean{SinglePass}.}
An empirical audit of Pretext's baseline corpus identified 22 recurring
bound-proof patterns~\cite{tscert-patterns}. While core patterns
(closed-effect visitors, two-state growth counts, dense appends,
location-kind framing, guarded parallel-array quantification,
term-indexed paths, and bitwise table indexing) rely on monomorphic
tolerant frames, Pretext's higher-order line walkers
(\code{walkPreparedLinesRaw}, \code{walkLineRanges},
\code{walkRichInlineLineRanges}) expose a fundamental expressiveness
limit of monomorphic footprints: a walker allocates a local cursor and
holds an invariant-bearing prepared handle, yet must allow arbitrary
callers' callbacks to mutate their own captured arrays or lazy
module-private caches.

TScert incorporates the full polymorphic effect language~\cite{tscert-effects}
directly into its proved verifier (\lean{Verification} and
\lean{SinglePass}), unifying monomorphic and polymorphic specifications
under a single \code{Effects<P, T>} syntax backed by ten proved rules
grouped into four mechanisms:
\begin{itemize}[leftmargin=1.5em,itemsep=1pt]
\item \emph{Bounded effect variables} (\ruleName{Bound}, \ruleName{Anch},
  \ruleName{Meet}, \ruleName{Inst}): quantify a callback's effect via
  \code{E extends AtMost<P>}, anchor \code{E} to locations allocated
  before the call, intersect both constraints, and instantiate or
  forward \code{E} at call sites (via \code{Join<E, P>}).
\item \emph{Per-module confined state} (\ruleName{Confined}): isolate
  unexported module-private caches under the region \code{"@state"}
  via world-monotone per-module location ownership, proving disjointness
  from external parameters and declared object-graph reach (\code{p.**}).
\item \emph{Scoped callbacks} (\ruleName{Callback-Inv},
  \ruleName{Callback-Pre}): propagate handle invariants and
  \code{@callbackRequires} preconditions into non-escaping callbacks.
\item \emph{Structural disjointness and extension} (\ruleName{Fields-Disj},
  \ruleName{Plain-Cells-Disj}, \ruleName{Elem-Len-Extend}): separate
  named object fields (\code{"fields"}) and plain element cells from
  spines and typed-array views (\code{"views"}), and preserve lengths of
  nested element arrays across outer spine extensions.
\end{itemize}
All ten rules are proved sound directly inside \lean{Verification}
against the full operational calculus and feed directly into
\lean{unitAccepted\_sound} with zero extra axioms and a single unified
verification mode \status{Proved in Lean}.

\needspace{16\baselineskip}
\begin{example}[Bounded effect-polymorphic walker]\label{ex:walker}
Modeling Pretext's heap-allocated streaming cursors, consider a walker
that allocates a local cursor object \code{c} and invokes an arbitrary
caller callback \code{visit}:
\begin{lstlisting}[language=TypeScript]
function walk<E extends AtMost<{ "xs[*]": "keep"; else: "any" }>>(
  xs: number[],
  visit: (i: number) => Effects<E, void>,
): Effects<E, number> {
  const c = { i: 0 };
  let sum = 0;
  /** @invariant safeInteger(c.i) && 0 <= c.i */
  while (c.i < xs.length) { visit(c.i); sum += xs[c.i]!; c.i++; }
  return sum;
}
\end{lstlisting}
A monomorphic callback effect \code{Effects<\{ values: "any"; spines: "grow" \}, void>}
would overwrite \code{c.i} (via \code{values: "any"}) and drop
$c.\code{i} < \len{\mathit{xs}}$. With effect polymorphism, at
\code{visit(c.i)} rule \ruleName{Bound} keeps \code{xs}'s spine via
\code{E}'s bound (\code{"xs[*]": "keep"}, while \code{else: "any"}
permits arbitrary writes elsewhere), rule \ruleName{Anch} confines
\code{E} to locations that existed before \code{walk} began (so
\code{visit} cannot touch the freshly allocated cursor \code{c.i}), and
\ruleName{Meet} combines both to preserve $c.\code{i} < \len{\mathit{xs}}$
(together with \code{safeInteger(c.i)}, the JSDoc predicate asserting
integrality of the \code{number}-typed field) and discharge
\code{xs[c.i]!} statically rather than trusting \code{!}. A caller
pushing into its own fresh array \code{visited} instantiates
\code{E = \{ "visited[*]": "extend" \}} via \ruleName{Inst} (since
\code{visited} is separate from \code{xs}), whereas passing a callback
that mutates \code{xs} is rejected.
\end{example}

\begin{table}[t]
\centering\small
\begin{tabularx}{\textwidth}{@{}lrr>{\raggedright\arraybackslash}X@{}}
\toprule
Pretext module & Units & Guards & Guard breakdown \& key obligations\\
\midrule
\code{src/line-break.ts} & 18 & 1 & Unguarded walker/stepper reads; 1 float domain guard (\code{Math.ceil}/\code{Math.min})\\
\code{src/layout.ts} & 19 & 3 & Polymorphic forwarding, callback invariants, API cursor validation\\
\code{src/rich-inline.ts} & 39 & 13 & Container writes, parallel-array handle invariants, API cursor checks\\
\code{src/prepare.ts} & 47 & 4 & Full handle invariants, field/cell disjointness, nested-array length preservation\\
\code{src/measurement.ts} & 71 & 6 & Confined module caches (\code{"@state"}), host/DOM checks, 1 bug fixed\\
\code{src/line-breaks.ts} & 98 & 11 & Packed DFA table guards, Unicode break decoding\\
\code{src/gecko-line-breaks.ts} & 34 & 2 & Packed Gecko break-table guards\\
\code{src/analysis.ts} & 43 & 3 & Segment analysis, throwing internal invariant checks\\
\code{src/han-kerning.ts} & 26 & 0 & Zero runtime guards; field-disjoint kerning helpers\\
\code{src/line-text.ts} & 6 & 0 & Zero runtime guards; 1 upstream bounds bug fixed\\
\code{src/graphemes.ts} & 5 & 5 & Packed grapheme-table decoding guards\\
\code{src/checked.ts} & 4 & --- & Centralized checked throw helpers (4 raw \code{throw} statements)\\
\midrule
\textbf{Total (12 modules)} & \textbf{410} & \textbf{48} & \textbf{410/410 under \lean{unitAccepted\_sound}; 0 raw \code{throw}s outside \code{checked.ts}; 0 workarounds}\\
\bottomrule
\end{tabularx}
\caption{End-to-end Pretext verification under TScert's single proved
verifier (9,804~LOC including two generated data files; all 410~units
accepted under \lean{unitAccepted\_sound} cold within the default 60\,s
per-stage timeout, zero extra axioms) \statuso{measured} \status{Proved in Lean}.}\label{tab:pretext}
\end{table}

\paragraph{Pretext results, guard audit, annotations, and bugs found.}
Table~\ref{tab:pretext} summarizes the end-to-end result across all 12
Pretext library modules (\statuso{measured}, audited mechanically by
\code{dev/pretext-guard-audit.mts}):
\begin{itemize}[leftmargin=1.5em,itemsep=2pt]
\item \textbf{Complete proved-mode acceptance with unguarded array reads:}
  all 410 code units (functions and partitioned module-initialization
  units) verify cold within the default 60\,s per-stage timeout under
  \lean{unitAccepted\_sound} with \textbf{zero extra axioms},
  \textbf{zero escape hatches}, and every
  array read (\code{a[i]}) proved in bounds statically without
  per-access runtime bounds checks. Proving full arithmetic bounds
  across Pretext's 9,669~LOC of library code uses 649 JSDoc
  specification tags (147 \code{@requires}, 129 \code{@ensures},
  341 \code{@invariant}, 20 \code{@stable}, 12 \code{@callbackRequires})
  and 405 effect/type annotations (226 \code{Effects}, 149 \code{Dense},
  20 \code{SafeInt}, 5 \code{Fresh}, 4 \code{AtMost}, 1 \code{Join}).
\item \textbf{Audited boundary/domain guards and behavior-preserving refactors:}
  all 4 raw \code{throw} statements are centralized in
  \code{src/checked.ts}. Across the 11 implementation files, every
  checked helper call is classified and audited mechanically:
  \textbf{48 throwing calls} (15 public-API boundary checks, 2 host/DOM
  boundary checks, 20 packed-table domain guards, 1 regex domain guard,
  1 floating-point domain guard, and 9 throwing internal invariant
  checks), plus \textbf{1 non-throwing} internal invariant check, with
  \textbf{0 verification workarounds} (no defensive runtime checks added
  solely for verifier incompleteness) and \textbf{0 unmarked guards}.
  Behavior-preserving structural refactors (such as copying a field into
  a local variable or splitting a deeply nested loop to stay within the
  60\,s timeout) are tracked by 43 \code{// REFACTOR} markers across
  seven predefined categories: \code{local-binding}~(11),
  \code{loop-shape}~(8), \code{effect-framing}~(8),
  \code{cfg-scaling}~(5), \code{map-materialization}~(4),
  \code{dense-write}~(4), and \code{branch-split}~(3).
\item \textbf{Two genuine upstream out-of-bounds bugs discovered}
  (reproduced directly under Node in \code{dev/pretext-bug-repros.mts}):
  \begin{enumerate}[leftmargin=1.4em,itemsep=1pt]
  \item \emph{\code{getGraphemeStart} (\code{src/line-text.ts}):}
    reading \code{ends[graphemeIndex - 1]!} returns \code{undefined}
    typed as \code{number} when a line range from a longer text is
    materialized against a shorter segment past its final grapheme,
    silently producing full-segment slices and \code{NaN} source
    offsets.
  \item \emph{\code{getCanvasFont} (\code{src/measurement.ts}):}
    indexing \code{families[...]} past a shorter generic-family list
    reads \code{undefined} and interpolates \code{"undefined"} into CSS
    font family strings.
  \end{enumerate}
  Separately, verification motivated two explicit public-API cursor
  boundary checks (\code{stepNextLine} in \code{layout.ts} and
  \code{layoutNextRichInlineLineRange} in \code{rich-inline.ts}) that
  reject malformed caller-supplied streaming cursors with
  \code{RangeError} instead of propagating \code{NaN} widths.
\end{itemize}

\subsection{Regression Suite and Adversarial Tests}\label{sec:suite}

Continuous verification relies on 3,876 pipeline cases
(\code{pipeline/cases.mts}: 1,699 positive, 2,034 negative, and 143
known incompleteness cases---valid programs currently rejected, tracked
so newly verified or regressed behavior is detected) covering storage
contracts, control flow, generics, classes, async/await, effect
polymorphism, per-module confinement, arithmetic, and host-object
families. These are backed by specialized test suites:
\code{node-runs.mts} (866 Node executions confirming that
runtime-unsound negative cases and native-contract counterexamples fail
under Node), \code{single-pass-controls.mts} (179 adversarial controls)
and \code{single-pass-mutations.mts} (forged AST inputs, corrupted
inference proposals, and mutation-testing builds of individual checker
rules), \code{compiler-api*.mts} (runtime compiler-API contract audits),
\code{stage-store.mts} and \code{observed-stages.mts} (cache replay and
sandbox confinement), and \lean{Verification.Tests.AxiomCheck} together
with \lean{Verification.FramingLogic.TolerantFrames.Tests.AxiomCheck}.

\section{Related Work}\label{sec:related}

\paragraph{Sound TypeScript and JavaScript type systems.}
Bierman, Abadi, and Torgersen~\cite{bierman2014understanding} formalized
TypeScript's structural type system and highlighted its intentional
unsoundnesses. Safe TypeScript~\cite{rastogi2015safe} and
StrongScript~\cite{richards2015concrete} recover soundness through
gradual typing and runtime tag/RTTI checks with compiler support. Static
TypeScript~\cite{ball2019static} compiles a restricted nominal subset
directly for microcontrollers. Refinement Types for
TypeScript~\cite{vekris2016refinement} applies SMT-based Liquid
typing~\cite{vazou2014refinement} to a TypeScript subset. TScert differs
along two axes: it incurs zero verifier-inserted runtime overhead
(erasing all types and annotations with no runtime wrappers), and its
core checker is proved sound inside Lean~4 against a mechanized
operational semantics rather than trusting an SMT-backed type checker.

\paragraph{Mechanized JavaScript semantics and verification.}
JSCert~\cite{bodin2014jscert} mechanized ECMAScript~5 in Coq with a
certified interpreter; JaVerT~\cite{santos2018javert} builds a
separation-logic symbolic execution toolchain over JavaScript; and
JISET/ESMeta~\cite{park2020jiset} extracts executable semantics directly
from the ECMA-262 specification text. TScert targets automated static
verification of strict TypeScript programs rather than full ES
specification extraction; connecting TScert's reviewed host contracts
and core calculus to an extracted specification such as ESMeta is
explicit future work.

\paragraph{Foundational soundness, subtyping, and framing.}
TScert's semantic model builds directly on step-indexed recursive
types~\cite{appel2001indexed,nakano2000modality,birkedal2012first} and
step-indexed worlds for higher-order mutable state~\cite{ahmed2004semantics},
with Wright--Felleisen safety~\cite{wright1994syntactic} and
receiver-relative methods inspired by Abadi and
Cardelli~\cite{abadi1996theory}.
Its coinductive subtyping certificates follow Amadio--Cardelli~\cite{amadio1993subtyping}
and Brandt--Henglein~\cite{brandt1998coinductive}, contrasting with
set-theoretic semantic subtyping~\cite{frisch2008semantic} because of
mutable allocation; non-regular generic interfaces follow
Solomon~\cite{solomon1978type} and kernel $F_{<:}$~\cite{pierce1994bounded}.
Its tolerant-frame footprints relate to Dynamic Frames~\cite{kassios2006dynamic},
Region Logic~\cite{banerjee2008regional}, Dafny's frame
conditions~\cite{leino2010dafny}, and monotonic state~\cite{ahman2018recalling},
while expressing per-step relational change bounds over kinded regions
without attaching permanent preorders to references or requiring
ownership types. Detailed comparisons of the modal framing logic and
polymorphic effect language appear in the companion working
notes~\cite{tscert-tf,tscert-effects}.

\section{Limitations, Open Work, and Conclusion}\label{sec:conclusion}

\paragraph{Open work.}
Five concrete engineering and theoretical directions guide TScert's
continued evolution:
\begin{enumerate}[leftmargin=1.5em,itemsep=2pt]
\item \textbf{Per-instance confined regions:}
  extending per-module confinement (\code{"@state"}) to per-instance
  representation regions (\code{x.@rep}) for encapsulated classes and
  user-defined collections.
\item \textbf{Whole-module and exceptional composition:}
  lifting per-SCC DAG theorems (\lean{sccDag\_safe}) and per-statement
  initialization soundness (\lean{initPartition\_sequence\_safe}) to
  whole-program execution soundness, and carrying checked effect
  specifications through \code{try}/\code{catch} exception handlers.
\item \textbf{Eliminating remaining lowering analyses and async intrinsics:}
  moving remaining lowering flow analyses into proved Lean, and
  replacing the three trusted async intrinsics (\code{\%Await\%},
  \code{\%AsyncReturn\%}, \code{\%AsyncComplete\%}) with a proved
  asynchronous entry judgment.
\item \textbf{Narrowing the operational TCB:}
  proving lowering simulation against an independent core-AST semantics
  and connecting audited library specifications to a mechanized ECMA-262
  specification.
\item \textbf{Broader arithmetic and invariant expressiveness:}
  supporting non-linear variable products, internal module/map
  representation invariants, and richer string-method length contracts
  catalogued in Pretext's patterns~\cite{tscert-patterns}.
\end{enumerate}

\paragraph{Conclusion.}
TScert demonstrates that foundational, mechanically verified type
safety for strict TypeScript is practical on real, mutable,
idiomatic codebases without ownership types or verifier-inserted
runtime overhead. By combining a stratified kinded step-indexed
operational model, positive recursive type equations, tolerant frames
with bounded effect polymorphism and per-module confinement,
safe-integer linear bounds, and a strict separation between untrusted
synthesis and a proved single forward pass, TScert's single proved
verifier (\lean{unitAccepted\_sound}, 315\,kLOC of Lean~4 with zero
\code{sorry} and zero project axioms) achieves 100\% proved modular
verification across its own 48.1\,kLOC verifiable front end (with only
504~LOC confined to four audited host-boundary wrappers) and verifies
static bounds across all 12 modules (410~units, 9,804~LOC) of Pretext
cold under the default 60\,s timeout while surfacing genuine upstream
bugs.

{\small
\bibliographystyle{plain}
\bibliography{references}

\begin{thebibliography}{10}

\bibitem{abadi1996theory}
Mart{\'\i}n Abadi and Luca Cardelli.
\newblock {\em A Theory of Objects}.
\newblock Springer, 1996.

\bibitem{ahman2018recalling}
Danel Ahman, C{\'e}dric Fournet, C{\u{a}}t{\u{a}}lin Hri{\c{t}}cu, Kenji
  Maillard, Aseem Rastogi, and Nikhil Swamy.
\newblock Recalling a witness: Foundations and applications of monotonic state.
\newblock {\em Proceedings of the ACM on Programming Languages},
  2(POPL):65:1--65:30, 2018.

\bibitem{ahmed2004semantics}
Amal~J. Ahmed.
\newblock {\em Semantics of Types for Mutable State}.
\newblock PhD thesis, Princeton University, 2004.

\bibitem{amadio1993subtyping}
Roberto~M. Amadio and Luca Cardelli.
\newblock Subtyping recursive types.
\newblock {\em ACM Transactions on Programming Languages and Systems},
  15(4):575--631, 1993.

\bibitem{appel2001indexed}
Andrew~W. Appel and David McAllester.
\newblock An indexed model of recursive types for foundational proof-carrying
  code.
\newblock {\em ACM Transactions on Programming Languages and Systems},
  23(5):657--683, 2001.

\bibitem{ball2019static}
Thomas Ball, Peli de~Halleux, and Micha{\l} Moskal.
\newblock Static {TypeScript}: An implementation of a static compiler for the
  {TypeScript} language.
\newblock In {\em Proceedings of the 16th ACM SIGPLAN International Symposium
  on Managed Programming Languages and Runtimes (MPLR)}, pages 105--116, 2019.

\bibitem{banerjee2008regional}
Anindya Banerjee, David~A. Naumann, and Stan Rosenberg.
\newblock Regional logic for local reasoning about global invariants.
\newblock In {\em ECOOP 2008 --- Object-Oriented Programming}, volume 5142 of
  {\em LNCS}, pages 387--411. Springer, 2008.

\bibitem{bierman2014understanding}
Gavin Bierman, Mart{\'\i}n Abadi, and Mads Torgersen.
\newblock Understanding {TypeScript}.
\newblock In {\em ECOOP 2014 --- Object-Oriented Programming}, volume 8586 of
  {\em LNCS}, pages 257--281. Springer, 2014.

\bibitem{birkedal2012first}
Lars Birkedal, Rasmus~Ejlers M{\o}gelberg, Jan Schwinghammer, and Kristian
  St{\o}vring.
\newblock First steps in synthetic guarded domain theory: Step-indexing in the
  topos of trees.
\newblock {\em Logical Methods in Computer Science}, 8(4:1), 2012.

\bibitem{bodin2014jscert}
Martin Bodin, Arthur Chargu{\'e}raud, Daniele Filaretti, Philippa Gardner,
  Sergio Maffeis, Daiva Naud{\v{z}}i{\=u}nien{\.e}, Alan Schmitt, and Gareth
  Smith.
\newblock A trusted mechanised {JavaScript} specification.
\newblock In {\em Proceedings of the 41st ACM SIGPLAN-SIGACT Symposium on
  Principles of Programming Languages (POPL)}, pages 87--100, 2014.

\bibitem{brandt1998coinductive}
Michael Brandt and Fritz Henglein.
\newblock Coinductive axiomatization of recursive type equality and subtyping.
\newblock {\em Fundamenta Informaticae}, 33(4):309--338, 1998.

\bibitem{tscert-effects}
Cristiano Calcagno.
\newblock An effect language for {TScert}: Relational effects, bounded effect
  polymorphism, and tolerant framing.
\newblock TScert Working Paper, \url{https://github.com/cristianoc/TScert},
  2026.

\bibitem{tscert-tf}
Cristiano Calcagno.
\newblock Tolerant frames: A modal account of fact preservation without
  ownership.
\newblock TScert Working Note, \url{https://github.com/cristianoc/TScert},
  2026.

\bibitem{tscert-patterns}
Cristiano Calcagno.
\newblock Tolerant frames in practice: {Pretext}'s patterns.
\newblock TScert Working Paper, \url{https://github.com/cristianoc/TScert},
  2026.

\bibitem{moura2021lean4}
Leonardo de~Moura and Sebastian Ullrich.
\newblock The {Lean 4} theorem prover and programming language.
\newblock In {\em Automated Deduction -- CADE 28}, volume 12699 of {\em LNCS},
  pages 625--635. Springer, 2021.

\bibitem{ecma262}
{Ecma International, TC39}.
\newblock {ECMAScript} language specification ({ECMA-262}).
\newblock \url{https://tc39.es/ecma262/}, 2026.

\bibitem{friedman1976inclusion}
Emily~P. Friedman.
\newblock The inclusion problem for simple languages.
\newblock {\em Theoretical Computer Science}, 1(4):297--316, 1976.

\bibitem{frisch2008semantic}
Alain Frisch, Giuseppe Castagna, and V{\'e}ronique Benzaken.
\newblock Semantic subtyping: Dealing set-theoretically with function, union,
  intersection, and negation types.
\newblock {\em Journal of the ACM}, 55(4):19:1--19:64, 2008.

\bibitem{kassios2006dynamic}
Ioannis~T. Kassios.
\newblock Dynamic frames: Support for framing, dependencies and sharing without
  restrictions.
\newblock In {\em FM 2006: Formal Methods}, volume 4085 of {\em LNCS}, pages
  268--283. Springer, 2006.

\bibitem{leino2010dafny}
K.~Rustan~M. Leino.
\newblock Dafny: An automatic program verifier for functional correctness.
\newblock In {\em Logic for Programming, Artificial Intelligence, and Reasoning
  (LPAR-16)}, volume 6355 of {\em LNCS}, pages 348--370. Springer, 2010.

\bibitem{pretext}
Cheng Lou.
\newblock Pretext: Pure {JavaScript}/{TypeScript} text measurement and layout
  library.
\newblock \url{https://github.com/chenglou/pretext}, 2026.

\bibitem{nakano2000modality}
Hiroshi Nakano.
\newblock A modality for recursion.
\newblock In {\em Proceedings of the 15th Annual IEEE Symposium on Logic in
  Computer Science (LICS)}, pages 255--266, 2000.

\bibitem{necula1997proof}
George~C. Necula.
\newblock Proof-carrying code.
\newblock In {\em Proceedings of the 24th ACM SIGPLAN-SIGACT Symposium on
  Principles of Programming Languages (POPL)}, pages 106--119, 1997.

\bibitem{park2020jiset}
Jihyeok Park, Jihee Park, Seungmin An, and Sukyoung Ryu.
\newblock {JISET}: {JavaScript} {IR}-based semantics extraction toolchain.
\newblock In {\em Proceedings of the 35th IEEE/ACM International Conference on
  Automated Software Engineering (ASE)}, pages 647--658, 2020.

\bibitem{pierce1994bounded}
Benjamin~C. Pierce.
\newblock Bounded quantification is undecidable.
\newblock {\em Information and Computation}, 112(1):131--165, 1994.

\bibitem{rastogi2015safe}
Aseem Rastogi, Nikhil Swamy, C{\'e}dric Fournet, Gavin Bierman, and Panagiotis
  Vekris.
\newblock Safe \& efficient gradual typing for {TypeScript}.
\newblock In {\em Proceedings of the 42nd Annual ACM SIGPLAN-SIGACT Symposium
  on Principles of Programming Languages (POPL)}, pages 167--180, 2015.

\bibitem{reynolds1983types}
John~C. Reynolds.
\newblock Types, abstraction and parametric polymorphism.
\newblock In {\em Information Processing 83, Proceedings of the IFIP 9th World
  Computer Congress}, pages 513--523. North-Holland, 1983.

\bibitem{richards2015concrete}
Gregor Richards, Francesco~Zappa Nardelli, and Jan Vitek.
\newblock Concrete types for {TypeScript}.
\newblock In {\em 29th European Conference on Object-Oriented Programming
  (ECOOP)}, volume~37 of {\em LIPIcs}, pages 76--100, 2015.

\bibitem{santos2018javert}
Jos{\'e}~Fragoso Santos, Petar Maksimovi{\'c}, Daiva
  Naud{\v{z}}i{\=u}nien{\.e}, Thomas Wood, and Philippa Gardner.
\newblock {JaVerT}: {JavaScript} verification toolchain.
\newblock In {\em Proceedings of the ACM on Programming Languages}, volume~2,
  pages 50:1--50:33, 2018.

\bibitem{solomon1978type}
Marvin~H. Solomon.
\newblock Type definitions with parameters.
\newblock In {\em Proceedings of the 5th ACM SIGACT-SIGPLAN Symposium on
  Principles of Programming Languages (POPL)}, pages 31--38, 1978.

\bibitem{vazou2014refinement}
Niki Vazou, Eric~L. Seidel, Ranjit Jhala, Dimitrios Vytiniotis, and
  Simon~Peyton Jones.
\newblock Refinement types for {Haskell}.
\newblock In {\em Proceedings of the 19th ACM SIGPLAN International Conference
  on Functional Programming (ICFP)}, pages 269--282, 2014.

\bibitem{vekris2016refinement}
Panagiotis Vekris, Benjamin Cosman, and Ranjit Jhala.
\newblock Refinement types for {TypeScript}.
\newblock In {\em Proceedings of the 37th ACM SIGPLAN Conference on Programming
  Language Design and Implementation (PLDI)}, pages 310--325, 2016.

\bibitem{wright1994syntactic}
Andrew~K. Wright and Matthias Felleisen.
\newblock A syntactic approach to type soundness.
\newblock {\em Information and Computation}, 115(1):38--94, 1994.

\end{thebibliography}
}

\end{document}